\documentclass[12pt]{article}
\usepackage{graphicx,psfrag,epsf}
\usepackage{enumerate}
\usepackage{natbib}
\usepackage{mathtools}
\usepackage{booktabs}
\usepackage{color}
\usepackage[english]{babel} 
\usepackage[protrusion=true,expansion=true]{microtype} 
\usepackage{amsmath,amsfonts,amsthm}
\usepackage{dsfont}
\usepackage{amssymb}
\usepackage{chngcntr}
\usepackage[toc,page]{appendix}
\usepackage{textcomp}
\usepackage{url}

\usepackage{array}
\usepackage{setspace}

\usepackage{soul}
\usepackage{multirow}
\usepackage{enumitem}
\usepackage[font = small,labelfont=bf,textfont=it]{subcaption}
\usepackage{xcolor}
\usepackage{tabularx}
\newcolumntype{Y}{>{\centering\arraybackslash}X}
\usepackage[font = small,labelfont=bf,textfont=it]{caption} 
\usepackage{footnote}
\usepackage{algorithm}
\usepackage[noend]{algpseudocode}
\usepackage{etoolbox}
\algblock{ParFor}{EndParFor}
\algnewcommand\algorithmicparfor{\textbf{for}}
\algnewcommand\algorithmicpardo{\textbf{do\ parallel}}
\algnewcommand\algorithmicendparfor{\textbf{end\ parallel\ for}}
\algrenewtext{ParFor}[1]{\algorithmicparfor\ #1\ \algorithmicpardo}
\algrenewtext{EndParFor}{\algorithmicendparfor}

\makeatletter
\def\BState{\State\hskip-\ALG@thistlm}

\newcommand{\distas}[1]{\mathbin{\overset{#1}{\kern\z@\sim}}}%

\newcommand{\bb}[1]{\boldsymbol{#1}}
\newsavebox{\mybox}\newsavebox{\mysim}
\newcommand{\distras}[1]{%
  \savebox{\mybox}{\hbox{\kern3pt$\scriptstyle#1$\kern3pt}}%
  \savebox{\mysim}{\hbox{$\sim$}}%
  \mathbin{\overset{#1}{\kern\z@\resizebox{\wd\mybox}{\ht\mysim}{$\sim$}}}%
}
\newtheorem{theorem}{Theorem}
\newtheorem{proposition}[theorem]{Proposition}
\newtheorem{corollary}{Corollary}
\newcommand{\be}{\begin{equation}}
\newcommand{\ee}{\end{equation}}
\newcommand{\bi}{\begin{itemize}}
\newcommand{\ei}{\end{itemize}}
\newcommand{\ben}{\begin{enumerate}}
\newcommand{\een}{\end{enumerate}}

\newcommand{\E}{\mathcal{E}}

\newcolumntype{K}[1]{\geq {\centering\arraybackslash}p{#1}}
\allowdisplaybreaks
\makeatother

\let\oldbibliography\thebibliography
\renewcommand{\thebibliography}[1]{\oldbibliography{#1}
\setlength{\itemsep}{0pt}} 

\newcommand{\blind}{0}

\patchcmd{\footnotemark}{\stepcounter{footnote}}{\refstepcounter{footnote}}{}{}

\usepackage{makecell}
\usepackage[section]{placeins}

\usepackage{hyperref}
\hypersetup{
    colorlinks=true,
    urlcolor=blue,
    citecolor=black
}

\begin{document}

\def\spacingset#1{\renewcommand{\baselinestretch}%
{#1}\small\normalsize} \spacingset{1}

\if1\blind
{
  \bigskip
  \bigskip
  \bigskip
  \begin{center}
    {\LARGE \bf Density Estimation through Power Tilting}
  \end{center}
  
  \small
  \vspace{1in}
} \fi

\if0\blind
{
  \bigskip
  \bigskip
  \bigskip
  \begin{center}
    {\LARGE \bf Density Estimation through Power Tilting}
    \vspace{.25cm}\\
    {V. Roshan Joseph\textsuperscript{1} and Brani Vidakovic\textsuperscript{2}}\vspace{.2cm}\\
    \textsuperscript{1}H. Milton Stewart School of Industrial and Systems Engineering, \\
    Georgia Institute of Technology\vspace{.2cm}\\
    \textsuperscript{2}Department of Statistics, Texas A\&M University
\end{center}
  \medskip
} \fi
\bigskip

\vspace{-0.5cm}
\begin{abstract}
\noindent This article proposes an improved kernel density estimator that aims at inferential tasks rather than visualization. The key idea is to introduce a one-parameter power transformation to implement the tilting estimator. We further enhance the estimator by using another one-parameter power transformation to achieve variable bandwidths. The pilot bandwidth is also optimized to further improve the performance. The three parameters are estimated using Bayesian methods, which promotes stable performance even with small sample sizes. Simulations using Marron-Wand densities show that the proposed method is fast, accurate, and robust compared to the state-of-the-art density estimation methods.
\end{abstract}

\noindent
{\it Keywords: Bayesian estimation; Cross validation; Kernel density estimation; Simulation-based inference; Variable bandwidths.}

\spacingset{1.45} 

\section{Introduction} \label{sec:intro}
Kernel density estimation is a useful tool for summarizing and visualizing the distribution of data. Suppose that the data $x_1,\ldots,x_n \in \mathbb{R}$  are generated from a distribution with density $f(x)$, then its kernel density estimate is given by
\begin{equation}\label{eq:kde}
    \widehat{f}(x)=\frac{1}{nh}\sum_{i=1}^n K\left(\frac{x-x_i}{h} \right),
\end{equation}
where $K(\cdot)$ is the kernel and $h$ its bandwidth. An example of a kernel is the Gaussian kernel given by
\begin{equation}\label{eq:Gaussian}
    K(t)=\frac{1}{\sqrt{2\pi}}e^{-t^2/2}.
\end{equation} 
There are many choices for the kernel, but choosing the right kernel is not as critical compared to choosing an appropriate bandwidth. A small bandwidth can make the density estimate very wiggly, resulting in too many modes, whereas a large bandwidth can oversmooth the data and we may miss the important modes in the data. There is a great deal of literature on carefully choosing the bandwidth. Please see the books \cite{silverman1986density}, \cite{scott1992multivariate}, and \cite{wand1994kernel} for details. For a more recent and concise introduction, see Ch. 10 of \cite{givens2013computational}.

This work focuses on accurately estimating the density for the purpose of statistical inference instead of visualization. Our motivation comes from the growing interest in simulation-based inference \citep{diggle1984monte, wood2010statistical}, which requires accurate nonparametric density estimates from simulated data. See \cite{cranmer2020frontier} for a recent review.

\cite{jones2005techreport, jones2009maximum} investigated one of the most comprehensive approaches to density estimation that integrates several of the previous ideas such as tilting \citep{grenander1956theory, scott1976nonparametric, hall1999reducing}, sharpening \citep{choi1999data, hall2002high}, and adaptive variable bandwidths \citep{breiman1977variable, abramson1982bandwidth, terrell1992variable}. Their kernel density estimate is of the form:
\begin{equation}\label{eq:jh}
    \widehat{f}(x)=\sum_{i=1}^n \frac{\lambda_i}{h_i}K\left(\frac{x-\mu_i}{h_i} \right),
\end{equation}
where $\lambda_i$'s are the weights satisfying $\lambda_i\ge 0 \;\forall i$  and $\sum_{i=1}^n \lambda_i=1$, $\mu_i$'s are new locations for the kernels, and $h_i$'s are the variable bandwidths. The use of weights in kernel density estimation is known as tilting and the use of different locations for the kernel centers is known by the name data sharpening. Based on extensive simulations, \cite{jones2005techreport} came to the conclusion that using data sharpening alone is the most promising approach, which was further investigated in \cite{jones2009maximum} by fixing the bandwidth at some ``known'' pilot value depending on the true density. However, estimating this pilot value from data using methods such as least squares cross-validation  did not yield good results. \cite{doosti2016making} theoretically investigated both tilting and sharpening methods with constant bandwidth, but their computation was too slow to use in practice. \cite{doosti2018nonparametric} proposed a more computationally efficient method focusing on tilting and a modified least squares cross-validation criterion.

The main contribution of this work is to replace the high-dimensional optimization of
individual kernel weights and bandwidths with a
three-parameter Bayesian formulation, retaining the
observations as kernel centers. We will show that by carefully choosing these three parameters and their priors, we can make the estimation faster and more stable.

The article is organized as follows. The proposed method is developed in Section 2. Then it is compared with several existing density estimation methods through simulations in Section 3. We conclude with some remarks in Section 4.

\section{Power Tilting}\label{sec:powertilt}
In this section, first we explain the bias in kernel density estimation and a power transformation-based tilting method that aims at improving the high-density regions. Then we explain how to improve the low-density regions through variable bandwidth. Finally, we put these two ideas together with pilot bandwidth estimation to give an improved estimator.

\subsection{Improving Peaks}
Let $g(t)=K(t/h)/h$, which is a probability density function. Then, the kernel density estimate in (\ref{eq:kde}) can be written as
\[ \widehat{f}(x)=\frac{1}{n}\sum_{i=1}^n g(x-x_i).\]
We can see that this is the sample analog of the integral
\[I(x)=\int g(x-u)f(u)du.\]
In other words, for fixed $h$, $\widehat{f}(x)\rightarrow I(x)\;a.s.$ pointwise as $n\rightarrow \infty$, which is different from the true density $f(x)$. The idea used in the density estimation literature to remove the bias $|I(x)-f(x)|$ is to let $h\rightarrow 0$ as $n\rightarrow \infty$. Classical analysis shows that the mean integrated squared error-optimal $h$ must decrease to $0$ at the rate $\mathcal{O}(n^{-1/5})$ \citep{silverman1986density}. However, for fixed $h$, the following result is true.

\begin{proposition}
    Assume that the data are generated from a density $f(x)$ with finite variance. Then, for fixed $h\in (0,\infty)$, as $n\rightarrow \infty$, the kernel density estimate in (\ref{eq:kde}) converges to a density that is more dispersed than $f(x)$.
\end{proposition}

The result follows from the fact that $I(x)$ is a convolution of two independent densities $g(v)$ and $f(u)$. That is, if we let $x=v+u$, where $v$ and $u$ are independent random variables with $v\sim g$ and $u\sim f$, then $x\sim I$. This also shows that $var(x)=var(v)+var(u)>var(u)$ since $var(v)\propto h^2>0$.

For a given $h>0$, the bias can be corrected if we can identify a probability density function $p(x)$ such that
\begin{equation}\label{eq:int}
    f(x)=\int g(x-u)p(u)du,
\end{equation}
which was already pointed out by \cite{hall1999reducing, hazelton2007reweighted}. Identifying such a density is not an easy task because we do not even know $f(x)$ and have only some data at hand. However, since we know that the kernel density estimate in (\ref{eq:kde}) can be made to work well by choosing a good $h$, we can try to find a $p$ close to $\widehat{f}$. Let $\widehat{f}_0(x)$ denote the kernel density estimate obtained using (\ref{eq:kde}) with a baseline bandwidth $h_0$ such as the Sheather-Jones estimate \citep{sheather1991reliable}. Then, we propose to choose $p$ using a power transformation:
\[p(x)=\frac{\widehat{f}_0^{\alpha}(x)}{\int \widehat{f}_0^{\alpha}(x) dx},\]
where $\alpha\ge 1$ and 
\[\widehat{f}_0(x)=\frac{1}{nh_0}\sum_{i=1}^n K\left(\frac{x-x_i}{h_0} \right).\]
The intuition behind this choice is that the overdispersion observed in Proposition 1 can flatten the estimated density causing underestimation of the density value at the mode, which can be corrected using a power transformation with an exponent greater than 1. The following result, although applicable only for a normal distribution, will be useful later on.
\begin{proposition}
    Suppose that $x$ has a normal distribution with variance $\sigma^2$. If we use a Gaussian kernel with $h<\sigma$ and $p(x)\propto f^{\alpha}(x)$, then (\ref{eq:int}) holds exactly when 
    \begin{equation}\label{eq:alpha_normal}
        \alpha=\frac{1}{1-h^2/\sigma^2}.
    \end{equation}
\end{proposition}
However, this may not work exactly for other distributions. In the Appendix, a first-order analysis is provided that explains when this method is likely to succeed and when it is likely to fail. 

In general, $p(x)$ can be incorporated in density estimation using weights. To see this, write the right side of the integral in (\ref{eq:int}) as
\begin{align*}
    \int g(x-u)p(u)du &=\int g(x-u)\frac{\widehat{f}_0^{\alpha}(u)}{\int \widehat{f}_0^{\alpha}(v) dv}du\\
    &=\int g(x-u)\frac{\widehat{f}_0^{\alpha}(u)/f(u)}{\int \widehat{f}_0^{\alpha}(v)/f(v) f(v) dv} f(u)du,
\end{align*}
which can be estimated using
\[\widehat{f}(x)=\frac{1}{n} \sum_{i=1}^n g(x-x_i)\frac{\widehat{f}_0^{\alpha}(x_i)/f(x_i)}{\frac{1}{n}\sum_{j=1}^n \widehat{f}_0^{\alpha}(x_j)/f(x_j)}.\]
Since $f$ is unknown, we again use $\widehat{f}_0$ instead to obtain
\begin{equation}\label{eq:fhat1}
    \widehat{f}(x; \alpha)=\frac{1}{h_0}\sum_{i=1}^n \lambda_i K\left(\frac{x-x_i}{h_0} \right),\;\; \lambda_i=\frac{\widehat{f}_0^{\alpha-1}(x_i)}{\sum_{j=1}^n \widehat{f}_0^{\alpha-1}(x_j)},
\end{equation}
which is the same as the tilting estimator \citep{hall1999reducing, hazelton2007reweighted, doosti2018nonparametric} except for a specific choice of the weights that depends only on a single power parameter. 

Let us now discuss the choice of $\alpha$. Least squares cross-validation is probably the most commonly used criterion for bandwidth selection in the density estimation literature \citep{rudemo1982empirical}, which can be used for the estimation of $\alpha$ as well. The squared error loss gives larger penalties for high-density regions, which would be appropriate if our aim were to understand the overall shape of the density. However, as mentioned earlier in the introduction, our aim is to use the estimated density for subsequent inference. In statistical inference, likelihood plays a major role, be it frequentist or Bayesian approach. 
Thus, as in \cite{jones2005techreport, jones2009maximum}, we propose to estimate $\alpha$ by maximizing the likelihood:
\begin{equation}\label{eq:loglik}
    \max_{\alpha} \sum_{i=1}^n \log\widehat{f}(x_i;\alpha),
\end{equation}
where we have fixed the bandwidth at $h_0$. However, we found through simulations that the method does not work well for small $n$. We can overcome this issue using a Bayesian regularization. Let $\pi(\alpha)$ be a prior for $\alpha$. Assume a shifted exponential distribution for the prior:
\[\pi(\alpha)= 2 e^{-2(\alpha-1)}, \;\alpha\ge 1,\]
where the rate $2$ is chosen so that the prior mean for $\alpha$ will be $1.5$.

Now, the maximum a posteriori (MAP) estimate of $\alpha$ is given by
\begin{equation}\label{eq:loglik1}
    \max_{\alpha\ge 1}\left\{ \sum_{i=1}^n \log\widehat{f}(x_i;\alpha)-2(\alpha-1)\right\}.
\end{equation}
Using (\ref{eq:alpha_normal}), the optimization is initialized at $(1-h_0^2/\widehat{\sigma}^2)^{-1}$, where $\widehat{\sigma}$ is the sample standard deviation of the data.

\subsection{Improving Tails}
Suppose that the data $y_1,\ldots,y_m$ are generated from a black-box model $f(\cdot|\bb\theta^*)$ whose likelihood is unavailable. However, for any given $\bb\theta$, we can generate $x_1(\bb\theta),\ldots,x_n(\bb\theta)$ from $f(\cdot|\bb\theta)$ through forward simulations. We can then compute a density estimate $\hat{f}_{\bb\theta}$ from the simulated data and make inference about $\bb\theta$ using $\hat{L}(\bb\theta)=\prod_{j=1}^m \hat{f}_{\bb\theta}(y_j)$. In such simulation-based inference problems \citep{cranmer2020frontier}, when $\bb\theta$ is far from $\bb\theta^*$, many of the $y_j$'s fall in the tails of $\hat{f}_{\bb\theta}$, and small values of $\hat{f}_{\bb\theta}(y_j)$ can dominate the inference. Therefore, it is important to estimate the low-density regions of $f(\cdot|\bb\theta)$ precisely. This can be achieved by using a larger bandwidth in the low-density regions and a smaller bandwidth in the high-density regions \citep{breiman1977variable}.

Consider a generalized version of Abramson's square-root law \citep{abramson1982bandwidth} for the bandwidth \citep[p. 351]{givens2013computational}:
\begin{equation}\label{eq:hi}
    h_i=h_0\left(\frac{\tilde{f}_0}{\widehat{f}_0(x_i)} \right)^{\beta}, \; i=1,\ldots,n,
\end{equation}
where $\beta\ge 0$ and $\tilde{f}_0>0$ is a scaling factor. \cite{silverman1986density} suggested taking $\tilde{f}_0$ to be the geometric mean:
\[\tilde{f}_0=\left\{ \prod_{i=1}^n\widehat{f}_0(x_i)\right\}^{1/n}.\]
When $\beta=0$, we have constant bandwidth, whereas $\beta=0.5$ gives Abramson's recommended bandwidth. Therefore, we restrict the search for optimal $\beta$ in $[0,.5]$. Now, the kernel density estimate becomes
\[\widehat{f}(x; \alpha, \beta)=\sum_{i=1}^n \frac{\lambda_i}{h_i} K\left(\frac{x-x_i}{h_i} \right)\]
with $\lambda_i$ given in (\ref{eq:fhat1}) and $h_i$ in (\ref{eq:hi}).

Because each observation contributes to the density estimate at its own location, maximizing
the ordinary likelihood may favor excessive local undersmoothing. We therefore
use leave-one-out likelihood cross-validation for estimating the bandwidth-related parameters \citep{habbema1974stepwise, bowman1984alternative}.
Thus, $\alpha$ and $\beta$ can be estimated by
\[\max_{\alpha,\beta}\sum_{i=1}^n\log \widehat{f}_{\sim i}(x_i; \alpha, \beta),\]
where $ \widehat{f}_{\sim i}$ denotes the kernel density estimate without the observation $x_i$. An approximate leave-one-out density can be easily computed using
\[\widehat{f}_{\sim i}(x_i; \alpha, \beta)= \frac{\widehat{f}(x_i; \alpha, \beta)-\lambda_iK(0)/h_i}{1-\lambda_i},\; i=1,\ldots,n.\]
This is an approximation because we have ignored the effect of the $i$th observation on $\lambda_i$ and $h_i$. Incorporating its effect will increase the computational cost, making optimization expensive. We found this to be unnecessary as it did not improve the performance of the method. Therefore, we proceed with the simpler approximate version of the leave-one-out density.

As mentioned earlier, a Bayes estimate would work better with small $n$. Assume a priori that we need only a constant bandwidth, which suggests the following prior for $\beta$: 
\[2\beta\sim \textrm{Beta}(1,2).\]
Thus, MAP estimates can be obtained using
\[\max_{\alpha\ge 1,\beta \in [0,.5)}\left\{\sum_{i=1}^n\log \widehat{f}_{\sim i}(x_i; \alpha, \beta)-2(\alpha-1)+\log (1-2\beta) \right\}.\]

\subsection{Overall Improvement}
Now that we have improved the peaks and tails of the density, we can focus on the overall improvement of the fit by choosing the baseline bandwidth value $h_0$. Thus, the optimization problem becomes
\[\max_{\alpha,\beta, h_0}\sum_{i=1}^n\log \widehat{f}_{\sim i}(x_i; \alpha, \beta, h_0),\]
where we have explicitly denoted the dependence of the kernel density estimate on $h_0$. To obtain a stable result, we place the prior \[\log h_0\sim \mathcal{N}(\log \bar{h},\tau^2),\] 
where $\bar{h}$ is a robust bandwidth value such as the Sheather-Jones estimate \citep{sheather1991reliable}. We choose $\tau^2=1/24$ so that the approximate 95\% prior interval for $h_0$ is $[\bar{h}/1.5,1.5\bar{h}]$. Thus, the MAP estimates are given by
\begin{align}
    \max_{\alpha\ge 1,\beta \in [0,.5), h_0>0} \sum_{i=1}^n\log \widehat{f}_{\sim i}(x_i; \alpha, \beta, h_0)-2(\alpha-1)+\log (1-2\beta) \nonumber\\
    - \log h_0-12(\log h_0-\log \bar{h})^2. \label{eq:finalestimate}
\end{align}

In summary, the proposed estimator is given by
\[\widehat f(x;\alpha,\beta,h_0)=
\frac{
\displaystyle\sum_{i=1}^n
\widehat f_0(x_i)^{\alpha-1}
\frac{1}{h_i}K\left(\frac{x-x_i}{h_i}\right)
}{
\displaystyle\sum_{i=1}^n\widehat f_0(x_i)^{\alpha-1}
}\]
with
$$
h_i=h_0\left(\frac{\widetilde f_0}{\widehat f_0(x_i)}\right)^\beta \;\textrm{and}\; \tilde{f}_0=\left\{ \prod_{i=1}^n\widehat{f}_0(x_i)\right\}^{1/n},
$$
where $\widehat f_0$ is the pilot density estimate with bandwidth $h_0$ and the three unknown parameters $(\alpha, \beta,h_0)$ are estimated from data using (\ref{eq:finalestimate}). Since this is an improvement to the tilting that involves two power parameters, we call the method  \textit{power tilting}. 

\section{Numerical Experiments}
To evaluate the performance of power tilting, consider the widely used 15 normal mixture densities in \cite{marron1992exact}. We use the built-in kernel density estimate in R as the baseline with Sheather-Jones bandwidth (denoted as ``SJ''). Four competing methods are also selected for comparison, the data sharpening method of \cite{jones2009maximum} (denoted as ``sharp''), the tilting method of \cite{doosti2018nonparametric} (denoted as ``tilt''), the diffusion estimator of \cite{botev2010kernel} (denoted as ``diff''), and the log-spline method of \cite{kooperberg1991study} (denoted as ``logspline''). We use our own R code to implement sharp, whereas tilt, diff, and logspline are implemented using the R packages \texttt{tiltdens} \citep{tiltdens}, \texttt{pmpp} \citep{pmpp}, and \texttt{logspline} \citep{logspline}, respectively. The proposed power tilting method that optimizes the three parameters $\alpha$, $\beta$, and $h_0$ (denoted as ``powtilt'') is implemented in our R package \texttt{powertilt}. All the methods except logspline use the Gaussian kernel in (\ref{eq:Gaussian}) with Sheather-Jones bandwidth if a pilot estimate is needed. The leave-one-out likelihood and $1-2\beta$ are floored at $10^{-300}$ before taking the logarithm to avoid numerical errors. 

We will evaluate the methods using three criteria: mean absolute error (MAE), Kullback-Leibler divergence (KL), and squared Hellinger distance (HD). Let $t_1,\ldots,t_N$ be $N=1,001$ equally spaced points in $[-3,3]$, which provides a common evaluation interval for the 15 densities. Then, the three criteria can be estimated as
\begin{align*}
    MAE &=\frac{1}{N}\sum_{i=1}^N \left| \widehat{f}(t_i)-f(t_i)\right|,\\
    KL &= \frac{1}{N}\sum_{i=1}^N f(t_i)\log\frac{f(t_i)}{\widehat{f}(t_i)},\\
    HD &=\frac{1}{N}\sum_{i=1}^N \left\{ \sqrt{\widehat{f}(t_i)}-\sqrt{f(t_i)}\right\}^2.
\end{align*}
MAE targets the visualization quality of the density estimate, whereas KL aims at its inferential quality. HD can be viewed as a compromise between MAE and KL. As mentioned in the introduction, in this work, we are more interested in KL but we cannot ignore MAE. In that sense, HD is a good metric to look at.

\begin{figure}[h!]
\begin{center}
\includegraphics[width = 1\textwidth]{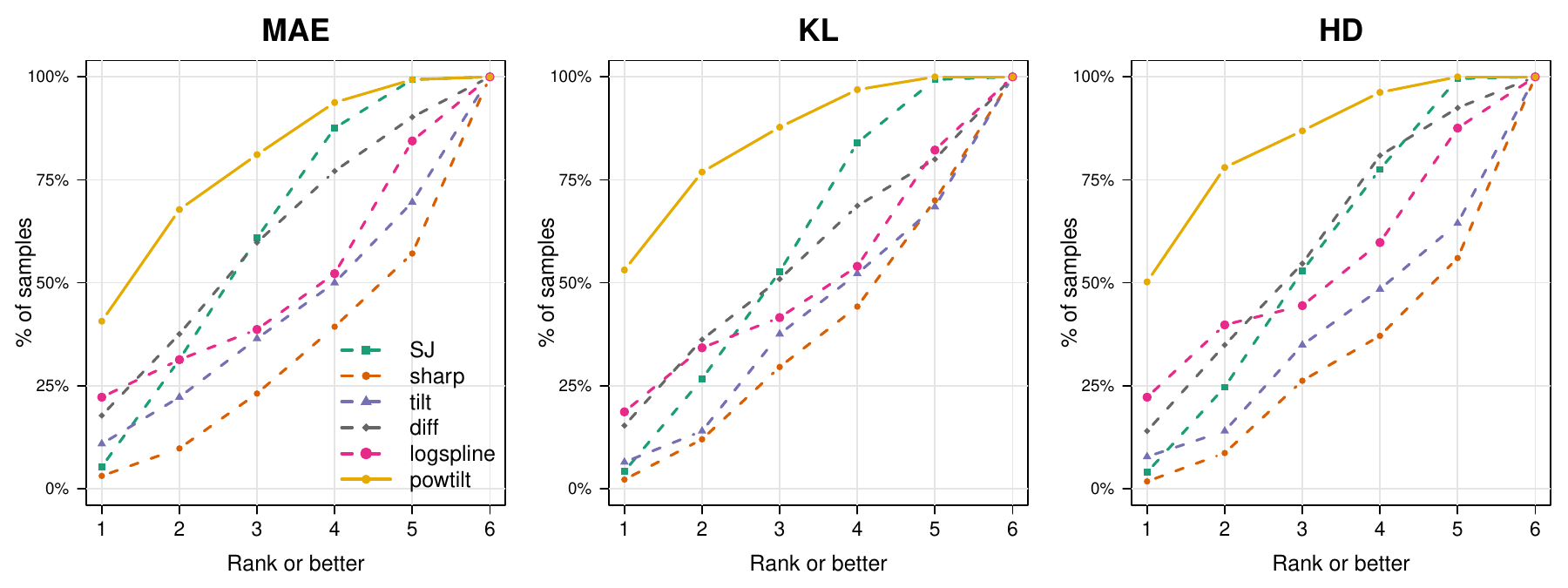} 
\caption{Cumulative rank plot for $n=500$: \% of the  450 samples (15 densities $\times$ 30 replications) on which each method ranks $r$ or better (1 = best). The power tilting method is shown in solid line, whereas the existing methods in dashed lines.}
\label{fig:rankplot}
\end{center}
\end{figure}

We repeated the simulations 30 times and ranked the six methods for the $15\times 30=450$ cases for $n=500$. Figure \ref{fig:rankplot} shows the cumulative rank plot for the six methods with respect to the three criteria. We can see that the power tilting method (solid line) performs better than the other five methods (dashed lines) under all three criteria. It is comforting to see that although we aimed at improving the inferential ability, the power tilting method does not sacrifice its visualization quality. An ablation study for the power tilting method is provided in the Appendix, which shows that all the three parameters $\alpha$, $\beta$, and $h_0$ contribute to the improvement.

\begin{figure}[h!]
\begin{center}
\includegraphics[width = 1\textwidth]{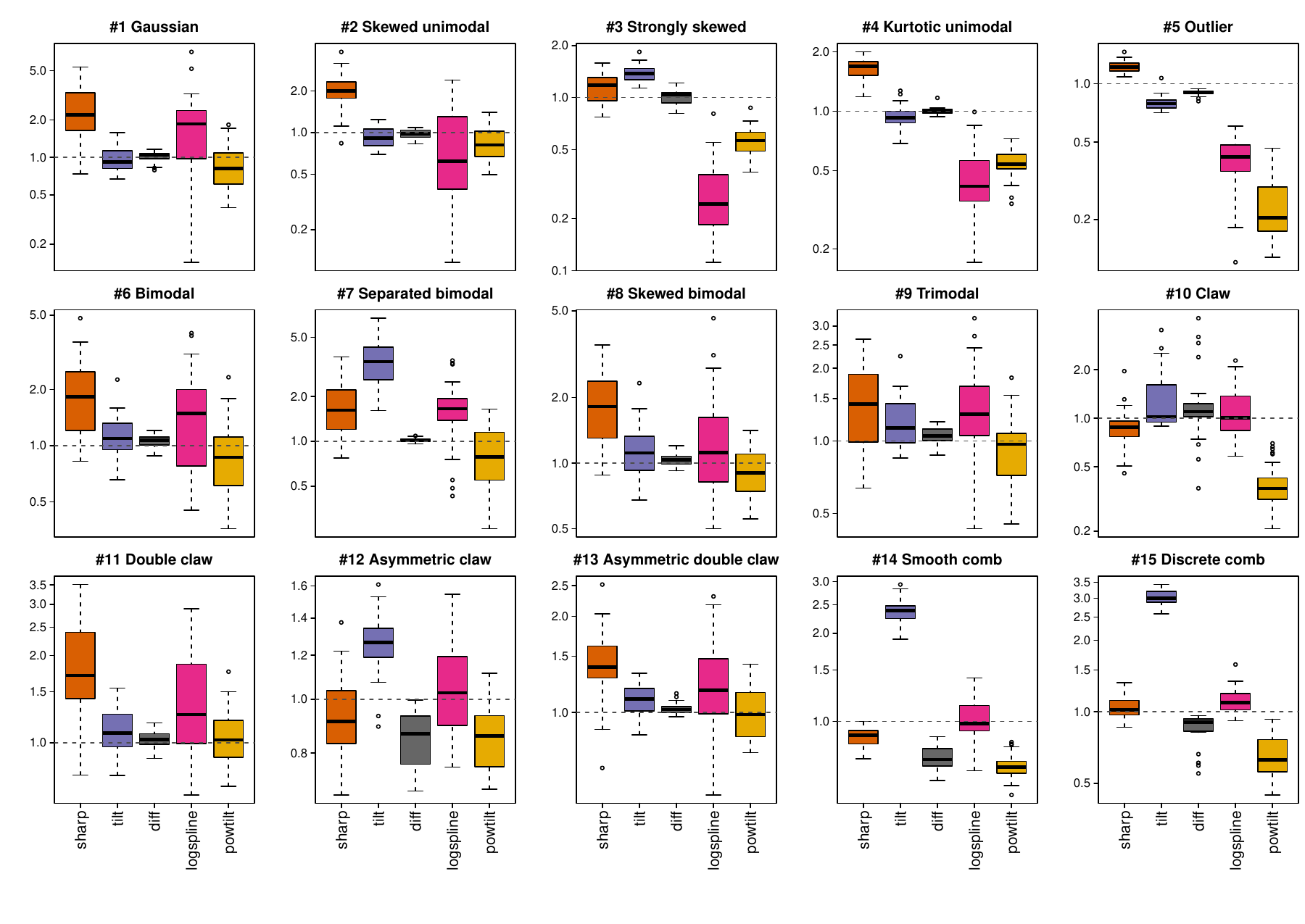} 
\caption{Boxplots of HD ratio with respect to SJ for $n=500$ under each density for the $15$ Marron-Wand densities. The methods shown are sharp, tilt, diff, logspline, and powtilt from left to right.}
\label{fig:HD}
\end{center}
\end{figure}

Boxplots of HD ratio with respect to SJ for each density are shown in Figure \ref{fig:HD}. Boxplots for MAE and KL are provided in the Appendix. Power tilting gives a large improvement for densities \#3, 4, 5, 10, 14, and 15, a moderate improvement for \#1, 2, 7, and 12, and is close to or slightly better than SJ for the remaining densities, which shows its robustness. The logspline method works well for densities \#2-5, but poorly for other densities. A quantitative summary is given in Table \ref{tab:summary_n500}. Relative to the Sheather–Jones estimator, power tilting reduces the geometric mean
of the error ratios by 11\%, 42\%, and 30\% under MAE, KL, and HD, respectively. The particularly pronounced improvement under KL supports
our emphasis on density estimation for inferential purposes.

\begin{table}[ht]
\centering
\small
\setlength{\tabcolsep}{4pt}
\begin{tabular}{lcccccccccc}
\toprule
 & \multicolumn{3}{c}{GM ratio to SJ} & \multicolumn{3}{c}{Better than SJ} & \multicolumn{3}{c}{Average rank} & Time \\
\cmidrule(lr){2-4} \cmidrule(lr){5-7} \cmidrule(lr){8-10}
Method & MAE & KL & HD & MAE & KL & HD & MAE & KL & HD & (s) \\
\midrule
SJ & 1.00 & 1.00 & 1.00 & -- & -- & -- & 2.73 & 2.93 & 3.00 & 0.052 \\
sharp & 1.18 & 1.31 & 1.36 & 3 & 3 & 3 & 5.07 & 4.67 & 5.07 & 2.58 \\
tilt & 1.18 & 1.26 & 1.30 & 3 & 3 & 4 & 4.40 & 4.27 & 4.47 & 3.58 \\
diff & 0.99 & 1.22 & 0.98 & 4 & 4 & 5 & 3.07 & 3.60 & 3.20 & 0.15 \\
logspline & 1.04 & 0.83 & 0.95 & 4 & 5 & 4 & 4.07 & 4.20 & 3.87 & \textbf{0.007} \\
powtilt & \textbf{0.89} & \textbf{0.58} & \textbf{0.70} & \textbf{12} & \textbf{14} & \textbf{14} & \textbf{1.67} & \textbf{1.33} & \textbf{1.40} & 0.21 \\
\bottomrule
\end{tabular}
\caption{Summary over the 15 Marron--Wand densities for $n=500$ (30 replications). GM ratio: geometric mean over the densities of the mean error, relative to SJ (below 1 is better than SJ). Better than SJ: number of densities on which the mean error is below that of SJ. Average rank: rank of the mean error among the six methods, averaged over the densities (1 = best). Time: mean computing time per fit in seconds (single thread). The best value in each column is in bold.}
\label{tab:summary_n500}
\end{table}

\begin{figure}[h!]
\begin{center}
\includegraphics[width = 1\textwidth]{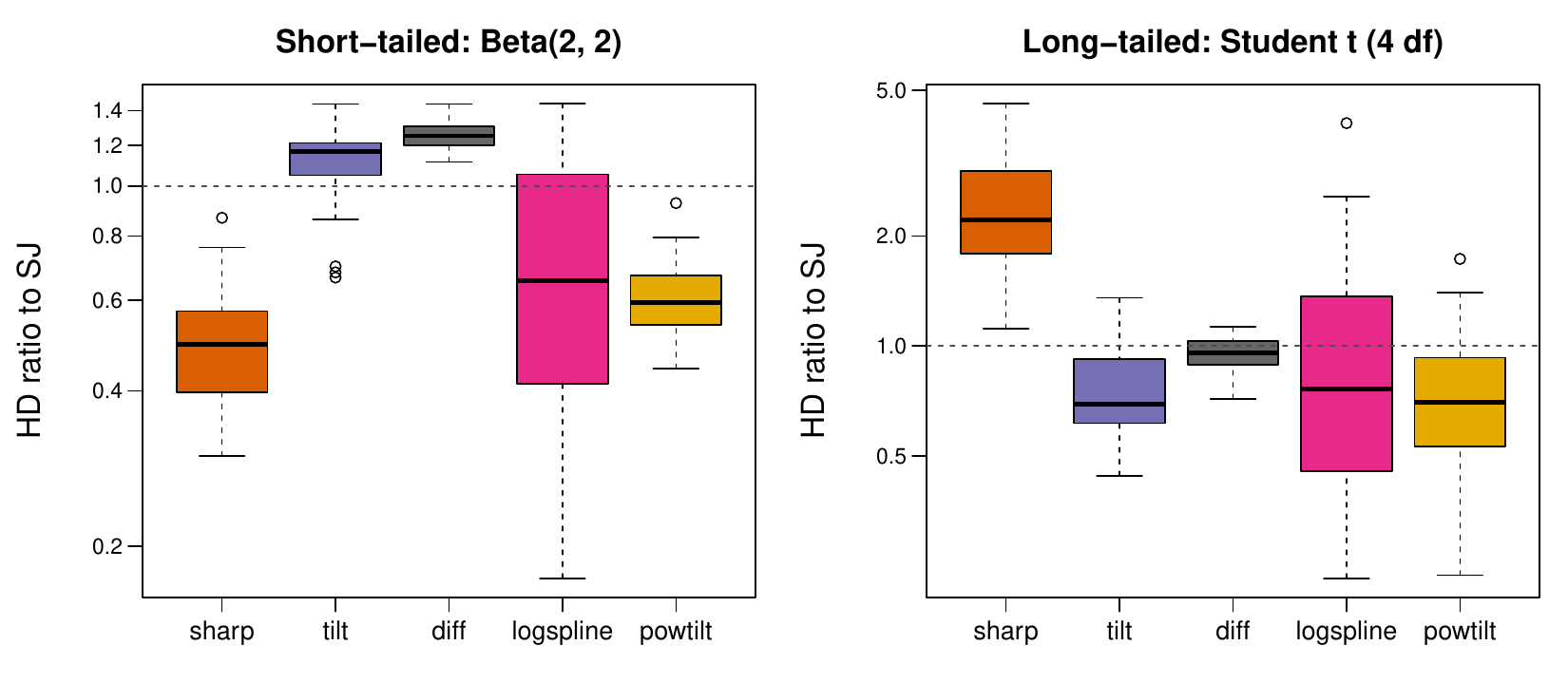} 
\caption{Boxplots of HD ratio with respect to SJ for $n=500$ for a short-tailed distribution (left) and a long-tailed distribution (right).}
\label{fig:tails}
\end{center}
\end{figure}

As a further check, we have simulated data from a Beta(2,2) and a t-distribution with $4$ degrees of freedom. Unlike the Marron-Wand densities, Beta(2,2) is a short-tailed distribution, whereas $t_4$ is a long-tailed distribution. The HD metric for the former is computed in the interval $[-.17,1.17]$ and the latter in $[-4,4]$. The results of 30 simulations with $n=500$ are shown as boxplots in Figure \ref{fig:tails}. We can see that sharp performed best in Beta(2,2) but very poorly in $t_4$, whereas tilt performed well in $t_4$ but poorly in Beta (2,2). On the other hand, power tilting performed well on both densities, clearly demonstrating its robustness.

\begin{figure}[h!]
\begin{center}
\includegraphics[width = 1\textwidth]{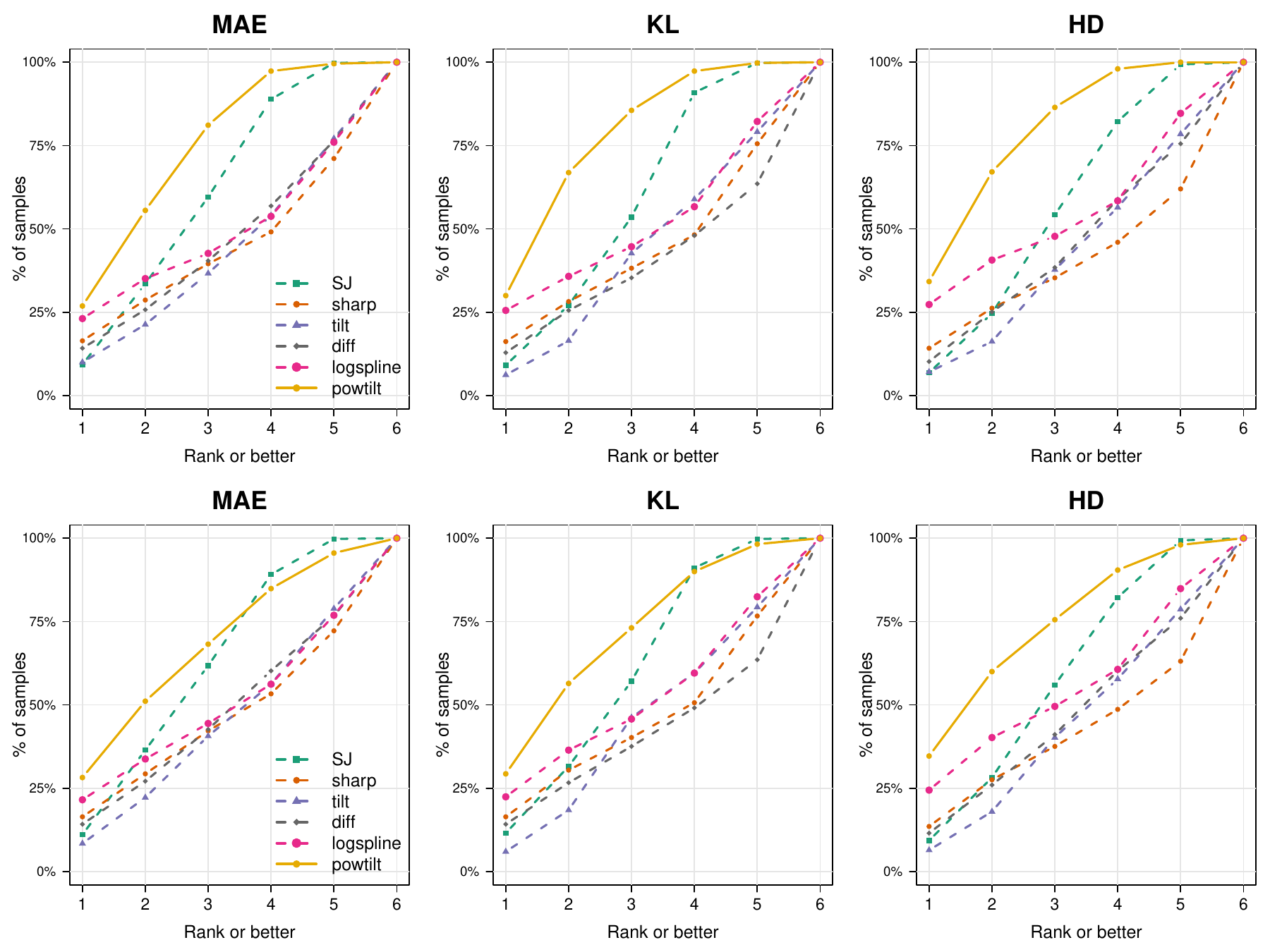} 
\caption{Cumulative rank plot for $n=100$. The top panels show the proposed Bayesian version and the bottom panels the frequentist version of power tilting. The power tilting method is shown in solid line, whereas the existing methods in dashed lines.}
\label{fig:rankplot100}
\end{center}
\end{figure}

Now consider the case of a smaller dataset with $n=100$. The cumulative rank plot of this case is shown in the top panels of Figure \ref{fig:rankplot100}. Although improvements are lessened, we can see that the performance of the power tilting  is still the best under all three criteria. To understand the effect of priors, we removed the priors from the optimizations and ran the simulations again. We can see in the bottom panels of Figure \ref{fig:rankplot100} that the power tilting method performs slightly worse compared to the Bayesian version in the top panels. Nevertheless, the unregularized power tilting estimator remains highly competitive with the alternative methods.

\begin{figure}[h!]
\begin{center}
\includegraphics[width = 1\textwidth]{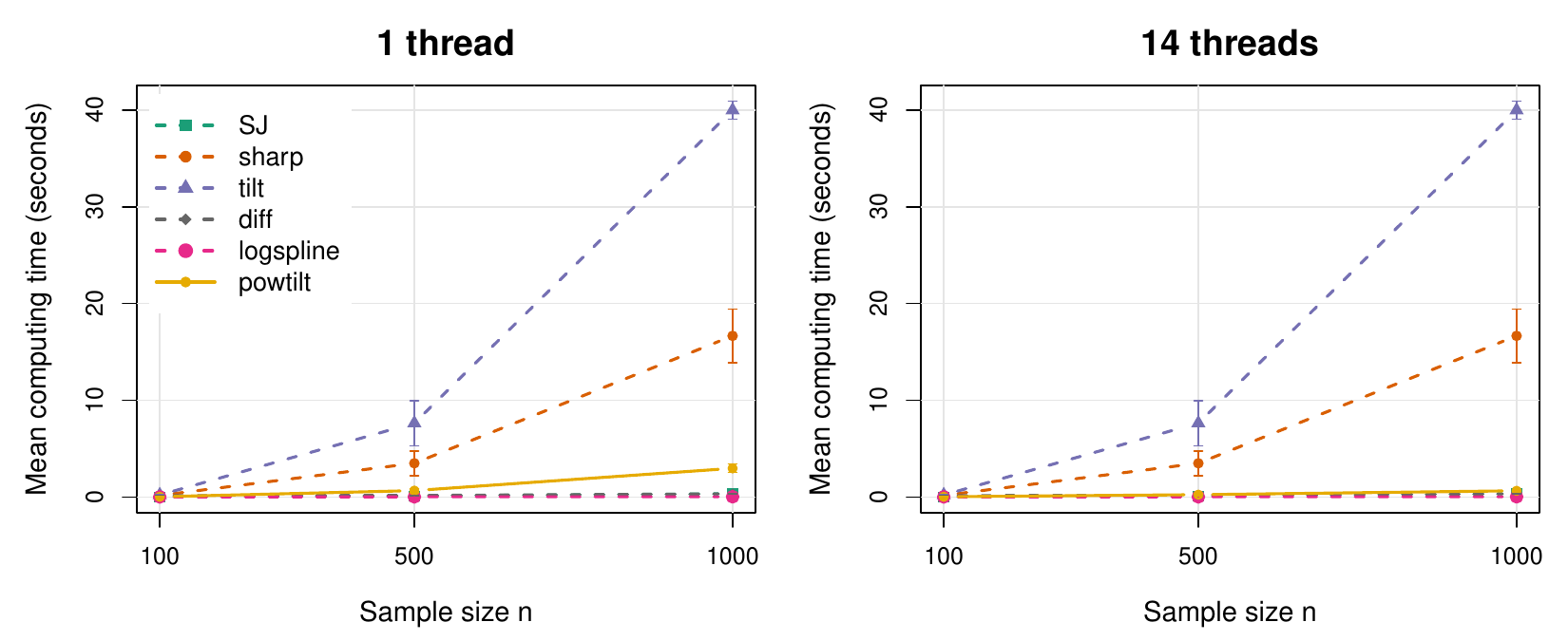} 
\caption{Computational time in seconds for the six methods using the claw density. In the left
plot, all methods use a single thread, whereas in the right plot, power tilting uses 14
threads and the remaining methods use a single thread. Means and standard errors are
computed using 10 replications. The power tilting method is shown by a solid line and the competing methods by dashed lines.}
\label{fig:time}
\end{center}
\end{figure}

To benchmark the computational time, the six methods were used to estimate the claw density with $n\in\{100,500,1000\}$. All computations were carried out in R 4.6.1 on a laptop with an Intel Core Ultra 7 155U processor (12 cores, 14 threads) and 16 GB of RAM, running Microsoft Windows 11 Enterprise (64-bit). Computing times are elapsed (wall-clock) times for a single run of each method, including bandwidth selection. All the methods are run on a single thread. Our \texttt{powertilt} package has the option to run in multiple threads. For a fair comparison, we ran all the simulations in a single thread, as well as in 14 threads for the power tilting method. Figure \ref{fig:time}  shows the mean computational time over 10 repetitions. The average run times at $n=500$ are reported in the last column of Table \ref{tab:summary_n500}. We can see that SJ and logspline are the fastest methods, closely followed by diff and powtilt.  These four methods are substantially faster than sharp and tilt.

\section{Conclusions}
Although the importance of tilting for density estimation has been recognized for a long time, it has not reached its potential because of the computational difficulty associated with estimating $n-1$ weights from $n$ data points. Even if we put aside the computational difficulties, the estimates obtained using the least squares cross-validation criterion are unstable and do not work well in many problems. We overcome these issues using a one-parameter power transformation. The method is further improved by using Abramson's variable bandwidths, which again uses another power transformation. This is why we named our method power tilting. We were able to achieve additional improvement by optimizing the pilot bandwidth.

Another major contribution of our work is in using Bayesian methods for estimation, which helped achieve improved performance in small samples. However, we do not perform a fully Bayesian inference and rely only on maximum-a-posteriori estimates because the computational speed is important for the inferential tasks that we aim to solve using the estimated density. In that sense, our method can also be viewed as a frequentist method that uses regularization. Nevertheless, the Bayesian viewpoint was helpful for us to choose the priors carefully, which avoids the tuning that is inherent in most regularization-based methods.

Extensive simulations carried out using Marron-Wand densities show robust performance of the proposed method compared to the existing methods. We hope that this improved density estimator will be useful in simulation-based inference, a topic that we plan to investigate in the future.

\vspace{.25in}
\noindent {\Large\bf Acknowledgments}

\noindent The research of Joseph is supported by  the U.S. National Science Foundation grant DMS-2310637 and Vidakovic by DMS-2515246.
\vspace{1in}

\vspace{.25in}
\noindent {\Large\bf Declaration of AI}

\noindent During the preparation of this work, the authors used AI to help check and refine the authors’ theoretical arguments in the Appendix and package the authors’ existing R code. The authors reviewed and edited the resulting text and take full responsibility for the content of the published article.

\bibliography{bibliography}
\newpage
\noindent {\Large\bf Appendix}
\setcounter{section}{0}
\renewcommand{\thesection}{A\arabic{section}}
\setcounter{figure}{0}
\renewcommand{\thefigure}{A\arabic{figure}}
\setcounter{table}{0}
\renewcommand{\thetable}{A\arabic{table}}

\section{First Order Analysis}

Write $\varepsilon=\alpha-1$, $H_f=\int f\log f$, $\ell=\log f-H_f$, and
$\langle g,k\rangle=\int gk$, $\|g\|^2=\langle g,g\rangle$. The function
$f\ell$ is the derivative of the tilted density
$q_\alpha=f^\alpha/\int f^\alpha$ at $\alpha=1$. It is therefore the only
direction in which the weight power can move the limit of the estimator.
We use the following conditions.
\begin{itemize}
\item[(A1)] $f>0$ is bounded, and $f''$ is bounded, uniformly continuous and
square integrable.
\item[(A2)] For some $\delta>0$, $\int f^{1-\delta}\log^2 f<\infty$ and
$\int f^{2-2\delta}\log^4 f<\infty$.
\item[(A3)] $K\ge0$ is symmetric, $\int K=1$, $\mu_2=\int t^2K(t)\,dt<\infty$,
$R(K)=\int K^2<\infty$, $h\to0$ and $nh\to\infty$.
\item[(A4)] $\max_{i\le n}|\log\hat f_0(x_i)-\log f(x_i)|=o_p(1)$.
\end{itemize}
Condition (A2) controls the tilt where $f$ is small; it holds, for example,
for Gaussian mixtures. Condition (A4) asks for relative consistency of the
pilot at the data points. It is the strongest condition, and it fails in very
light tails unless the pilot bandwidth is adapted there. Proposition~\ref{prop:bias}
therefore describes the effect of the weight power on the bulk of the
distribution.

\begin{proposition}[First-order bias]\label{prop:bias}
Assume (A1)--(A4) and let $\alpha=1+ch^2$ with $c\in\mathbb R$ fixed. Then
$\hat f(x;\alpha)=\hat f^{\,\rm or}(x)\{1+o_p(h^2)\}$, where
$\hat f^{\,\rm or}$ is the estimator with oracle weights $f(x_i)^{\alpha-1}$.
Its large-sample limit is
$$
f_h=f+h^2\Bigl\{\tfrac{\mu_2}{2}f''+c\,f\ell\Bigr\}+o(h^2)
$$
in $L^2$ and at every $x$. The variance of $\hat f^{\,\rm or}(x)$ is
$(nh)^{-1}f(x)R(K)\{1+o(1)\}$, the same as for the ordinary kernel estimate.
The leading integrated squared bias
$h^4\|\tfrac{\mu_2}{2}f''+cf\ell\|^2$ is minimized at
$c^*=-(\mu_2/2)\langle f'',f\ell\rangle/\|f\ell\|^2$. There it equals
$(1-\rho^2)\,h^4\|\tfrac{\mu_2}{2}f''\|^2$, with
$\rho^2=\langle f'',f\ell\rangle^2/(\|f''\|^2\|f\ell\|^2)\in[0,1]$.
\end{proposition}

\begin{proof}
\textit{Step 1: oracle limit.} Let $w=f^{\varepsilon}$, and let $K_h(t)=K(t/h)/h$.
The oracle estimator is the ratio $A_n(x)/B_n$, where
$$
A_n(x)=n^{-1}\sum_i w(x_i)K_h(x-x_i),\qquad B_n=n^{-1}\sum_i w(x_i).
$$
We have
$\E A_n(x)=\int K_h(x-u)w(u)f(u)\,du$, and by the law of large numbers
$B_n\to Z_\varepsilon=\int f^{1+\varepsilon}$, which is finite by (A1)--(A2).
Hence the large-sample limit is $f_h=K_h*q_\alpha$, where
$q_\alpha=f^{1+\varepsilon}/Z_\varepsilon$.

\textit{Step 2: expansion of the tilted density.} Write
$f^{1+\varepsilon}=f\{1+\varepsilon\log f+r_\varepsilon\}$ with
$r_\varepsilon=e^{\varepsilon\log f}-1-\varepsilon\log f$. Taylor's theorem
gives $|r_\varepsilon|\le\tfrac12\varepsilon^2\log^2 f\,e^{|\varepsilon\log f|}$.
For $|\varepsilon|<\delta$, the factor $e^{|\varepsilon\log f|}$ is bounded by
$\max(\|f\|_\infty^{\delta},f^{-\delta})$. Condition (A2) then gives
$\int f|r_\varepsilon|=O(\varepsilon^2)$ and $\|fr_\varepsilon\|=O(\varepsilon^2)$.
Integrating, $Z_\varepsilon=1+\varepsilon H_f+O(\varepsilon^2)$. Therefore
$$
q_\alpha=\frac{f(1+\varepsilon\log f)+fr_\varepsilon}{1+\varepsilon H_f+O(\varepsilon^2)}
=f+\varepsilon f\ell+s_\varepsilon,\qquad \|s_\varepsilon\|=O(\varepsilon^2),
$$
where $s_\varepsilon$ collects $fr_\varepsilon$ and the
$O(\varepsilon^2)$ terms of the denominator expansion. These are bounded in
$L^2$ by (A2), since $\|f\log f\|<\infty$.

\textit{Step 3: smoothing.} Write
$K_h*q_\alpha=K_h*f+\varepsilon K_h*(f\ell)+K_h*s_\varepsilon$. By (A1) and
(A3), a second-order Taylor expansion of $f$ under the integral gives
$K_h*f=f+\tfrac12\mu_2h^2f''+o(h^2)$, uniformly in $x$ and in $L^2$. Because
$K\ge0$ and $\int K=1$, convolution with $K_h$ is a contraction on $L^2$.
Since $f\ell\in L^2$, the approximate-identity property gives
$\|K_h*(f\ell)-f\ell\|\to0$. Hence $\varepsilon K_h*(f\ell)=\varepsilon f\ell+o(\varepsilon)$
and $\|K_h*s_\varepsilon\|\le\|s_\varepsilon\|=O(\varepsilon^2)$. With
$\varepsilon=ch^2$, this gives
$f_h=f+h^2\{\tfrac{\mu_2}{2}f''+cf\ell\}+o(h^2)$ in $L^2$. The same
argument with the supremum norm in place of the $L^2$ norm gives the pointwise
statement wherever $f\ell$ is continuous.

\textit{Step 4: replacing the oracle weights by the pilot.} Let
$w_n(x_i)=\hat f_0(x_i)^{\varepsilon}$. By (A4),
$$
\max_i\left|\frac{w_n(x_i)}{w(x_i)}-1\right|\le e^{|\varepsilon|\,o_p(1)}-1=o_p(h^2).
$$
Every term in the numerator and the denominator of the estimator is
nonnegative. Changing each weight by a factor in $[1-\eta,1+\eta]$ therefore
changes the estimate by a factor between $(1-\eta)/(1+\eta)$ and
$(1+\eta)/(1-\eta)$.
Hence $\hat f(x;\alpha)=\hat f^{\,\rm or}(x)\{1+o_p(h^2)\}$, as stated.

\textit{Step 5: variance.} We have
$$
\operatorname{var}A_n(x)=n^{-1}\Bigl\{\int K_h^2(x-u)w^2(u)f(u)\,du-(\E A_n)^2\Bigr\}.
$$
Since $K_h^2$ concentrates at $x$ and $w(x)=f(x)^{ch^2}\to1$, this equals
$(nh)^{-1}f(x)R(K)\{1+o(1)\}$. The denominator satisfies
$B_n=Z_\varepsilon+O_p(n^{-1/2})$ with $Z_\varepsilon\to1$. By the delta
method,
$$
\operatorname{var}\{A_n(x)/B_n\}=(nh)^{-1}f(x)R(K)\{1+o(1)\}+O(n^{-1}),
$$
which is the variance of the ordinary kernel estimate at first order.

\textit{Step 6: optimal power.} Put $a=\tfrac{\mu_2}{2}f''$ and $g=f\ell$.
Then $\|a+cg\|^2=\|a\|^2+2c\langle a,g\rangle+c^2\|g\|^2$ is a quadratic in
$c$, with $\|g\|>0$ because $f$ is not constant. Its minimizer is
$c^*=-\langle a,g\rangle/\|g\|^2$, and its minimum is
$\|a\|^2-\langle a,g\rangle^2/\|g\|^2=\|a\|^2(1-\rho^2)$. By the
Cauchy--Schwarz inequality $\rho^2\in[0,1]$, with $\rho^2=1$ only when $f''$
is proportional to $f\ell$. That happens for the Gaussian, where
$f''=f(x^2-1)$ and $f\ell=-f(x^2-1)/2$ after standardization.
\end{proof}

\setcounter{corollary}{0}
\begin{corollary}\label{cor:amise}
Under the conditions of Proposition~\ref{prop:bias}, with $c=c^*$, the
asymptotic mean integrated squared error is
$$
\tfrac14\mu_2^2h^4(1-\rho^2)\|f''\|^2+(nh)^{-1}R(K).
$$
Its minimum over $h$ is $(1-\rho^2)^{1/5}$ times the minimum for the ordinary
kernel estimate, attained at a bandwidth larger by the factor
$(1-\rho^2)^{-1/5}$. The rate $n^{-4/5}$ is unchanged.
\end{corollary}
\begin{proof}
Add the integrated variance from Step 5 to the minimal integrated squared
bias from Step 6, and minimize over $h$ in the usual way.
\end{proof}

Two consequences follow. First, the power must approach one as the bandwidth
shrinks: for $\alpha$ fixed away from one, $q_\alpha\ne f$ and the bias does
not vanish. A power of the form $\alpha=1+ch^2$ with $c$ fixed cannot change
the $O(h^2)$ rate. Unless $\rho^2=1$, it lowers only the leading constant
(Corollary~\ref{cor:amise}), and the factor $(1-\rho^2)^{1/5}$ in
Table~\ref{tab:rho} is never below $0.67$ except for the two densities
whose leading bias is removed entirely. Second, $\rho^2$ is a computable property of $f$. It
measures how well the curvature $f''$ is aligned with the log-density
direction $f\ell$ that the power can reach. Table~\ref{tab:rho} reports
$\rho^2$ for the Marron--Wand densities. It is $1$ for
the Gaussian and essentially $1$ for the separated bimodal density, where the
leading bias vanishes and higher-order terms take over. It exceeds $0.7$ for
the skewed unimodal, outlier and bimodal densities. It falls below $0.06$ for
the double and asymmetric claws and the smooth comb, whose fine features have
scales very different from those of the bulk. These values give testable
predictions for the experiments, which generally agrees with the boxplots shown in the next Section. The improved performance of the power tilting methods despite low values of $\rho^2$ for the densities \#11-15 indicates the positive effect of optimizing $\beta$ and $h_0$.

\begin{table}[tbp]
\centering
\caption{First-order effect of the weight power on the Marron--Wand
densities. Here $\rho^2$ is the fraction of the leading integrated squared
bias that an optimal power removes, $c^*$ gives the first-order optimal
$\alpha^*=1+c^*h^2$ for a Gaussian kernel, and the last column is the factor
applied to the optimal mean integrated squared error. A dash marks densities
whose leading bias is removed entirely.}
\label{tab:rho}
\begin{tabular}{rlrrr}
\toprule
\# & Density & $\rho^2$ & $c^*$ & $(1-\rho^2)^{1/5}$\\
\midrule
1 & Gaussian & 1.000 & 1.0 & ---\\
2 & Skewed unimodal & 0.860 & 1.9 & 0.675\\
3 & Strongly skewed & 0.266 & 24.0 & 0.940\\
4 & Kurtotic unimodal & 0.454 & 17.3 & 0.886\\
5 & Outlier & 0.806 & 53.6 & 0.721\\
6 & Bimodal & 0.739 & 2.4 & 0.764\\
7 & Separated bimodal & 1.000 & 4.0 & ---\\
8 & Skewed bimodal & 0.505 & 3.4 & 0.869\\
9 & Trimodal & 0.477 & 4.1 & 0.878\\
10 & Claw & 0.613 & 43.2 & 0.827\\
11 & Double claw & 0.042 & 229.6 & 0.992\\
12 & Asymmetric claw & 0.030 & 31.9 & 0.994\\
13 & Asymmetric double claw & 0.024 & 115.8 & 0.995\\
14 & Smooth comb & 0.054 & 125.7 & 0.989\\
15 & Discrete comb & 0.195 & 74.7 & 0.958\\
\bottomrule
\end{tabular}
\end{table}

\newpage
\section{Additional Plots}

\begin{figure}[h!]
\begin{center}
\includegraphics[width = 1\textwidth]{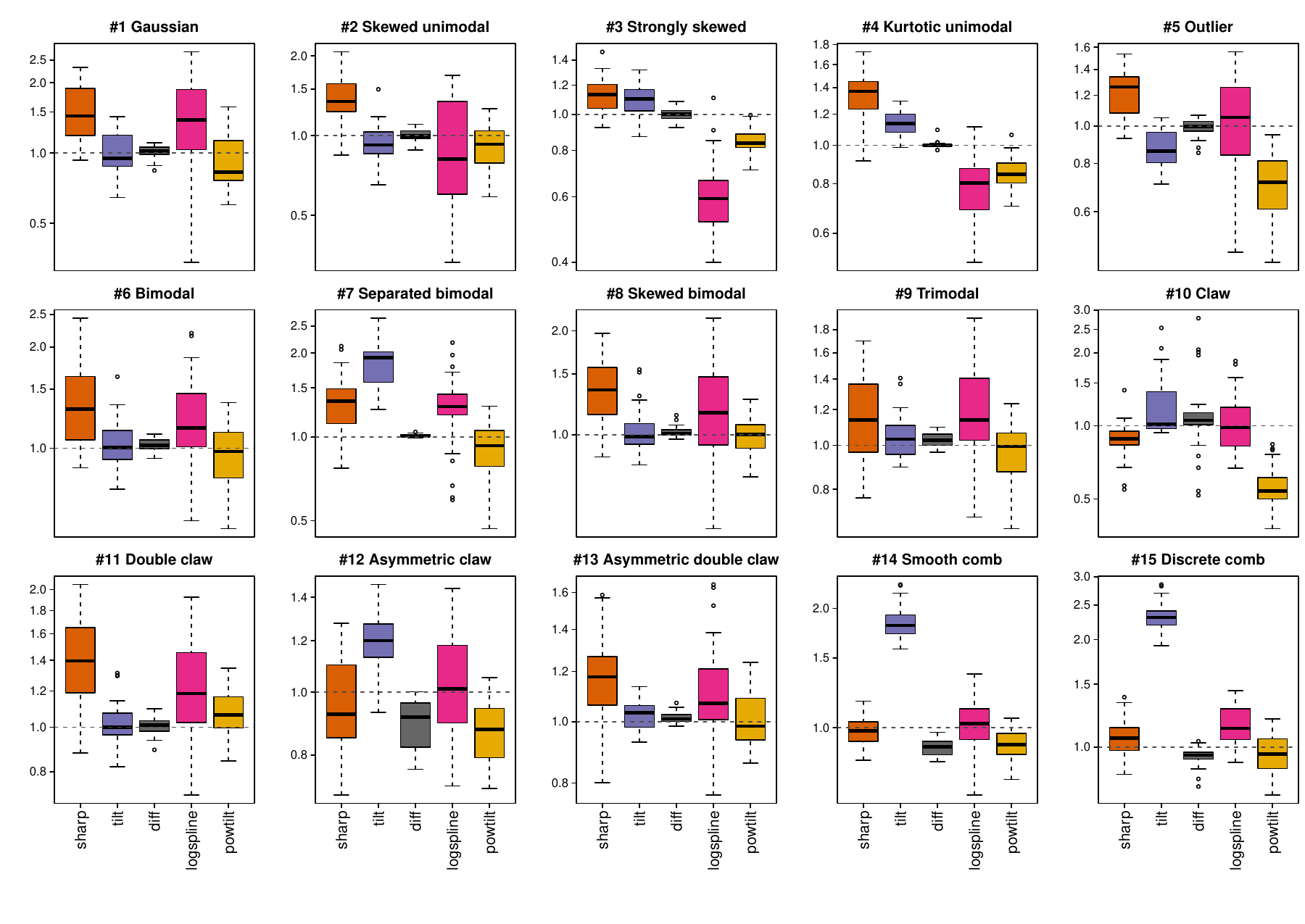} 
\caption{Boxplots of MAE ratio with respect to SJ for $n=500$ under each density for the $15$ Marron-Wand densities. The methods shown are sharp, tilt, diff, logspline, and powtilt from left to right.}
\label{fig:RMSE}
\end{center}
\end{figure}

\begin{figure}[h!]
\begin{center}
\includegraphics[width = 1\textwidth]{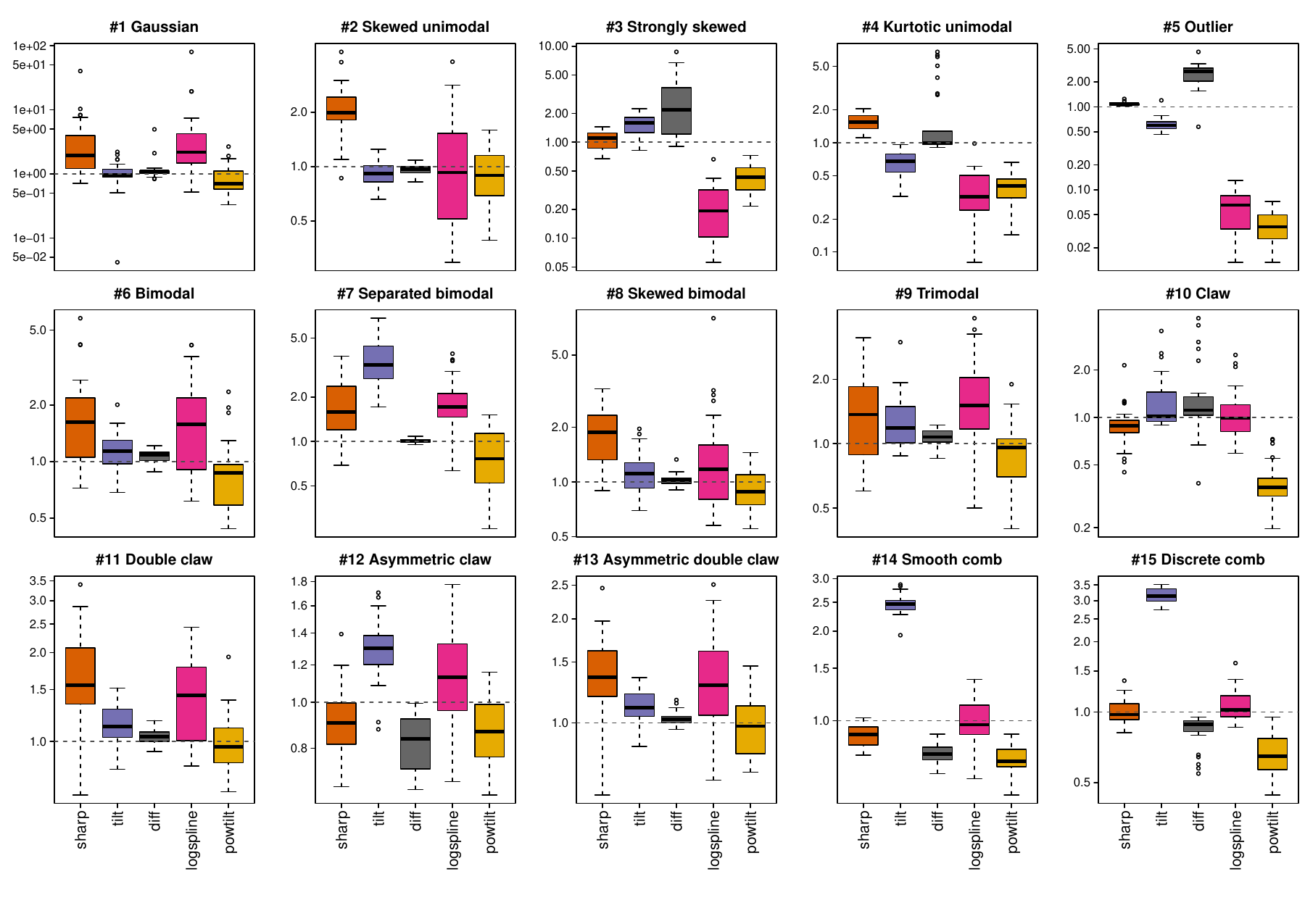} 
\caption{Boxplots of KL ratio with respect to SJ for $n=500$ under each density for the $15$ Marron-Wand densities. The methods shown are sharp, tilt, diff, logspline, and powtilt from left to right.}
\label{fig:KL}
\end{center}
\end{figure}

\begin{figure}[h!]
\begin{center}
\includegraphics[width = 1\textwidth]{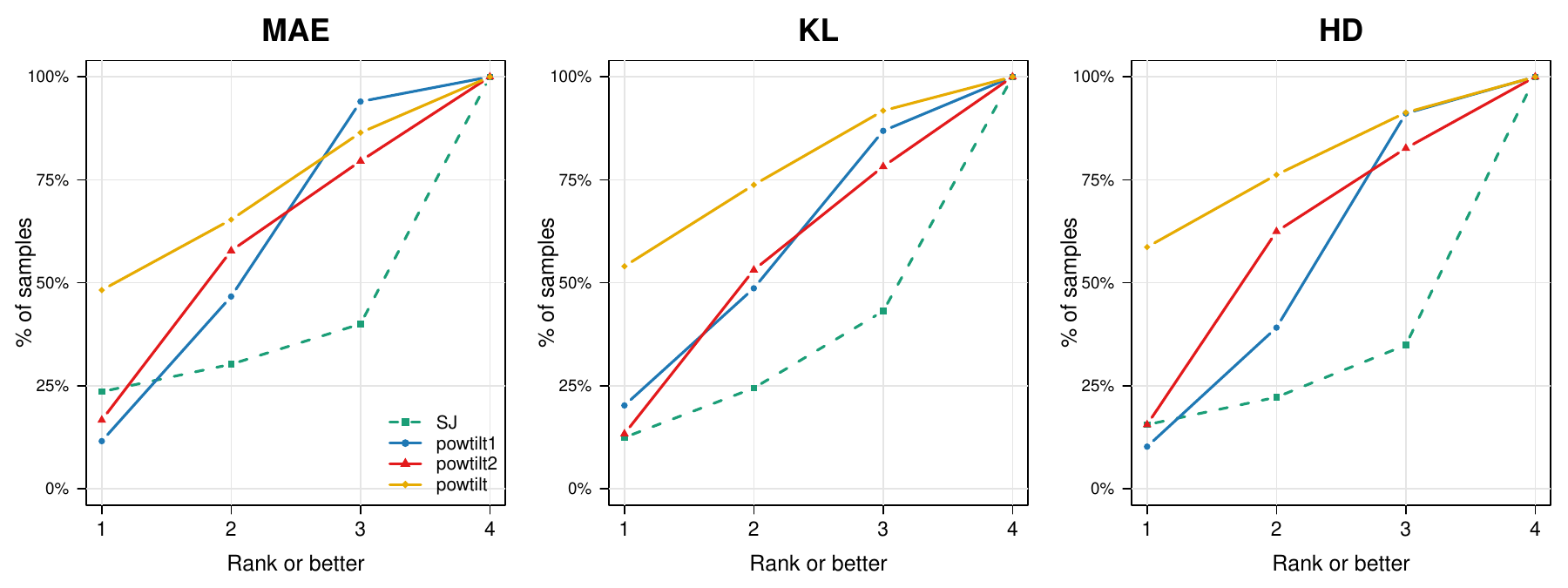} 
\caption{Ablation study: cumulative rank plot for $n=500$: \% of the  450 samples (15 densities $\times$ 30 replications) on which each method ranks $r$ or better (1 = best). powtilt1 optimizes only $\alpha$, powtilt2 optimizes both $\alpha$ and $\beta$, and finally the proposed method powtilt optimizes all the three parameters $\alpha$, $\beta$, and $h_0$.}
\label{fig:KL}
\end{center}
\end{figure}

\end{document}